\documentclass[11pt]{article}
\usepackage[a4paper,left=20mm,right=20mm,top=18mm,bottom=18mm,includeheadfoot,headheight=15pt,headsep=4mm]{geometry}
\usepackage{iftex}
\ifPDFTeX
  \usepackage[T1]{fontenc}
  \usepackage{lmodern}
\else
  \usepackage{fontspec}
\fi
\usepackage{microtype}
\usepackage{amsmath,amssymb,amsthm,booktabs,graphicx,float}
\usepackage{placeins}
\usepackage[hidelinks]{hyperref}
\hypersetup{
  pdftitle={A Decoder Exploiting Lift Structure in Binary Quantum LDPC Codes},
  pdfauthor={Yoji Uchiyama and Kenta Kasai},
  pdfsubject={Decoding binary quantum LDPC codes using the finite-field representation of a low-weight binary lift}
}

\theoremstyle{definition}
\newtheorem{lemma}{Lemma}
\newtheorem{definition}{Definition}
\newtheorem{proposition}{Proposition}

\DeclareMathOperator{\rowspan}{row}
\DeclareMathOperator{\rank}{rank}
\DeclareMathOperator{\wt}{wt}
\DeclareMathOperator{\supp}{supp}
\newcommand{\F}{\mathbb{F}}
\newcommand{\CodeParams}[3]{[[#1,#2,#3]]}
\newcommand{\BinaryPoint}{0.050}

\newcommand{\BinaryFER}{4.07\times10^{-4}}

\newcommand{\ComparisonNBFER}{1.07\times10^{-6}}

\begin{document}

\begin{center}
  {\Large\bfseries A Decoder Exploiting Lift Structure\\[2pt]in Binary Quantum LDPC Codes\par}
  \smallskip
  {\large Yoji Uchiyama\qquad Kenta Kasai\par}
  {\small Science Tokyo\par}
\end{center}
\noindent\textbf{Abstract.}\quad
We propose a decoder that exploits the lift structure of binary quantum low-density parity-check (LDPC) codes to decode a measured binary syndrome. In a suitable basis, each sparse binary block in the second lift represents multiplication by a finite-field element. The decoder uses this correspondence to group binary checks into symbol checks and estimate error-pattern probabilities by nonbinary belief propagation (BP). It then uses the bit marginals to obtain a binary correction consistent with the measured syndrome. Each check contains six blocks with at most two ones per row and column, so each physical check acts on at most 12 qubits. All four rate-$1/3$ examples attain this bound for both $X$ and $Z$ checks. On the $\CodeParams{1458}{486}{14}$ code over a depolarizing channel with perfect syndrome measurements, the observed frame error rate at depolarizing probability $\BinaryPoint$ was $\BinaryFER$ for the binary decoder and $\ComparisonNBFER$ for the proposed decoder, about $1/380$ of the binary decoder's rate.

\section{Introduction}\label{sec:intro}

We propose a decoder that uses the lift structure of a binary quantum LDPC code to estimate errors on its physical qubits. The second lift replaces each variable position by $m$ qubits and each check by $m$ binary checks. Each binary edge block represents multiplication by a field element, so the decoder can read the $m$ measured syndrome bits as the value of one symbol check. Belief propagation (BP) on these checks passes a likelihood for each $m$-bit pattern of an error component.

Earlier work assigned field coefficients to a pair of binary quasi-cyclic check matrices, expanded them into commuting binary checks, and decoded the measured syndromes over the extension field~\cite{kasai-et-al-bdd}. A later decoder used a joint prior for the $X$ and $Z$ components over $\F_{256}$~\cite[Methods, Eq.~(37)]{komoto-kasai}. The number of qubits in a physical stabilizer check depends on the binary matrices representing its coefficients. For example, the published rate-$0.5$ instance with $n=8192$ and $P=128$ has eight symbols per check~\cite[Table~1]{komoto-kasai}. Expanding the published coefficients for seed 501~\cite{komoto-kasai-data} by Eqs.~(7)--(10) of that paper gives maximum check weights of 45 for $X$ and 46 for $Z$, over 2048 rows of each type.

In our second lift, each edge of the first, circulant-permutation lift carries a binary block of row and column weight at most two. Six edges enter each check, so at most 12 qubits participate in a physical check, independently of block size. The four examples in Table~\ref{tab:main-results} have lengths from 1458 to 9522 and extension degrees $9,23,26$. Each has rate $k/n=1/3\simeq0.333$ and attains maximum check weight 12 for both types.

We evaluate decoding on the $\CodeParams{1458}{486}{14}$ code. The proposed decoder uses symbol reliabilities to select a binary correction. Its observed frame error rate (FER) was lower than that of the qubit-level binary decoder at every physical error probability measured for both decoders (Fig.~\ref{fig:fer}).

\section{Binary lift structure used by the decoder}\label{sec:instance}

The wiring of the first lift and the blocks placed on its edges in the second lift specify which qubits and checks the decoder groups together. We first define the blocks as binary matrices and bound the physical check weight. Section~\ref{sec:representations} derives the decoder from a field representation of the same blocks.

\subsection{First lift by pair-partition circulant permutations}

Regular quasi-cyclic CSS codes can be constructed from pairs of arrays of circulant permutation matrices~\cite{hagiwara-imai-qc}. For the first lift we use a pair of such arrays with a specified pairing of shared positions. Take $J\ge1$ and even $L\ge2$. For each of the $X$ and $Z$ check types, replace each entry of a $J\times L$ base array by a $P\times P$ circulant permutation matrix. Choose the shifts so that the variable positions shared by an $X$ and a $Z$ check occur in pairs, as in the pair-partition (PP) construction~\cite[Secs.~II-B--II-C]{okada-kasai}\cite[Sec.~III-A]{design-principles}. The resulting PP check matrix of each type has column weight $J$ and row weight $L$. Each block is a permutation matrix, so each of the $LP$ variable positions meets $J$ checks of each type, and each check meets $L$ variable positions. All four examples in Table~\ref{tab:main-results} use $(J,L)=(2,6)$.

\subsection{Second lift by sparse binary blocks}\label{sec:binary-lift}

Replace each variable position by $m$ physical qubits and each check by $m$ binary checks. Suppose $m$ satisfies Proposition~\ref{prop:type-ii-existence} and divides $P$. Write $[t]$ for the unique representative in $\{0,\ldots,m\}$ such that $t\equiv\pm[t]\pmod{2m+1}$. Let $e_1,\ldots,e_m$ be the unit columns of $\F_2^m$, and set $e_0=0$. For each label $1\le i\le m$, define the binary block $B_i$ by its columns,
\[
 B_i e_j=e_{[i+j]}+e_{[i-j]},\qquad 1\le j\le m
\]
At each nonzero position of the first lift, place $B_i$ on the $X$ side and $B_i^{\mathsf T}$ on the $Z$ side, using the label assigned on the respective side. Place zero blocks elsewhere. An initial label $u$ gives label $[2^ru]$ at cyclic position $0\le r<P$. Choose initial labels so that the two block products from each pair of shared positions agree. Their contributions to $H_XH_Z^{\mathsf T}$ cancel, giving a binary CSS code. The supplement lists the initial labels for all four examples~\cite{data}. Equation~\eqref{eq:coefficient-placement} gives the placement along the cycle.

Each column of $B_i$ has at most two ones. The condition for a one at $(k,j)$, namely $k\equiv\pm i\pm j\pmod{2m+1}$ for some signs, is symmetric in $k,j$. Thus each row also has weight at most two (Proposition~\ref{prop:multiplication-properties}). Each first-lift check contributes $L$ blocks, and each variable position meets $J$ blocks of each type. The second-lift binary matrices therefore have row weight at most $2L$ and column weight at most $2J$, independently of $m$ and $P$. Both check types attain the row bound $2L=12$ in all four examples in Table~\ref{tab:main-results}.

For the decoding experiment we take $P=27$ and $m=9$. The second lift replaces the 162 variable positions by 1458 physical qubits, giving the $\CodeParams{1458}{486}{14}$ code. Each of $H_X,H_Z$ has 486 rows. Their row weights range from 10 to 12 with mean $34/3\simeq11.33$, and their maximum column weight is four. Table~\ref{tab:main-results} includes three further instances. Appendix~\ref{sec:construction} describes block placement and the choice of extension degree. Appendices~\ref{sec:results} and~\ref{sec:distance-data} detail the distance verification.

\FloatBarrier
\begin{table}[!htbp]
  \centering
\caption{Parameters of the binary PP codes. The first row gives the code used for decoding. In each first-lift PP check matrix, $J$ is the column weight and $L$ is the row weight. Here $P$ is the circulant size, $m$ the extension degree, $n$ and $k$ the numbers of physical and logical qubits, and $d$ the distance. Rates are rounded to three decimal places. Maximum check weights are the largest row weights for each type.}
  \label{tab:main-results}
  \begin{tabular}{rrrrlrc}
    \toprule
$J$ & $L$ & $P$ & $m$ & Code $\CodeParams{n}{k}{d}$ & Rate $k/n$ & Max. check weight $(X,Z)$ \\
    \midrule
    2 & 6 & 27 & 9  & $\CodeParams{1458}{486}{14}$           & $0.333$ & $(12,12)$ \\
    2 & 6 & 54 & 9  & $\CodeParams{2916}{972}{16}$           & $0.333$ & $(12,12)$ \\
    2 & 6 & 26 & 26 & $\CodeParams{4056}{1352}{32\le d\le34}$ & $0.333$ & $(12,12)$ \\
    2 & 6 & 69 & 23 & $\CodeParams{9522}{3174}{30\le d\le46}$ & $0.333$ & $(12,12)$ \\
    \bottomrule
  \end{tabular}
\end{table}

\section{Decoding with the symbol representation of the second lift}\label{sec:representations}

Identify the binary coordinate $e_j$ with $\beta_j$ in the type-II optimal normal basis $(\beta_1,\ldots,\beta_m)$ of Appendix~\ref{sec:normal-basis-properties}. By the type-II basis product identity~\eqref{eq:product}~\cite{gao-lenstra}, the field element corresponding to $B_i e_j$ is $\beta_{[i+j]}+\beta_{[i-j]}=\beta_i\beta_j$, where $\beta_0=0$. Thus $B_i$ represents multiplication by $\beta_i$. Symmetry gives the same interpretation for the transposed blocks on the $Z$ side. An earlier construction expands field coefficients using a companion matrix and its powers, with transposed blocks on the $Z$ side~\cite[Secs.~III-C and V-D]{kasai-degeneracy}. The type-II basis used here limits each selected block to at most two ones per row and column. Related block representations over the four-element field appear in~\cite[Apps.~B.3 and D.2]{group-valued}.

The decoder can therefore read $m$ measured syndrome bits as one symbol-check value. We use these checks to obtain bit reliabilities and select a correction for the original binary code.

\subsection{Two representations of the measured syndrome}

Let $H_X,H_Z$ be the check matrices of the binary CSS code. The independent depolarizing channel applies $I$ with probability $1-\varepsilon$ and each of $X,Y,Z$ with probability $\varepsilon/3$ on each qubit. Write the error components as binary row vectors $x,z$. The decoder receives the perfectly measured syndromes $s_X=H_Xz^{\mathsf T}$ and $s_Z=H_Zx^{\mathsf T}$ (the code-capacity model~\cite[Sec.~3.2]{panteleev-kalachev}). The prior on $(x_i,z_i)$ has four states. A $Y$ error sets both bits to one, and the symbol prior retains this dependence.

Write $\mathcal H_X=(h^X_{cv})$ and $\mathcal H_Z=(h^Z_{cv})$ for the symbol-check matrices. Each nonzero entry is the basis element whose multiplication matrix occupies block $(c,v)$ of the corresponding binary check matrix. Group the $X$ and $Z$ error bits on the $m$ qubits at position $v$ into the field elements $\xi_v=\sum_{\ell=1}^m x_{v,\ell}\beta_\ell$ and $\zeta_v=\sum_{\ell=1}^m z_{v,\ell}\beta_\ell$. Encode the $m$ measured bits in check group $c$ in the same basis to obtain $\sigma^X_c$ and $\sigma^Z_c$. The error symbols range over the entire field. A candidate is syndrome-consistent precisely when every row satisfies
\begin{equation}\label{eq:symbol-syndromes}
 \sum_v h^X_{cv}\,\zeta_v=\sigma^X_c,
 \qquad
 \sum_v h^Z_{cv}\,\xi_v=\sigma^Z_c
 \quad\text{in }\F_{2^m}.
\end{equation}
Expanding either equality in the basis recovers its $m$ measured binary checks. Grouping the qubits also preserves the joint prior, since the symbol prior is the product of the constituent four-state qubit priors. The exact posterior conditioned on the syndrome is therefore unchanged.

\begin{figure}[!t]
\centering
\includegraphics[width=.98\linewidth]{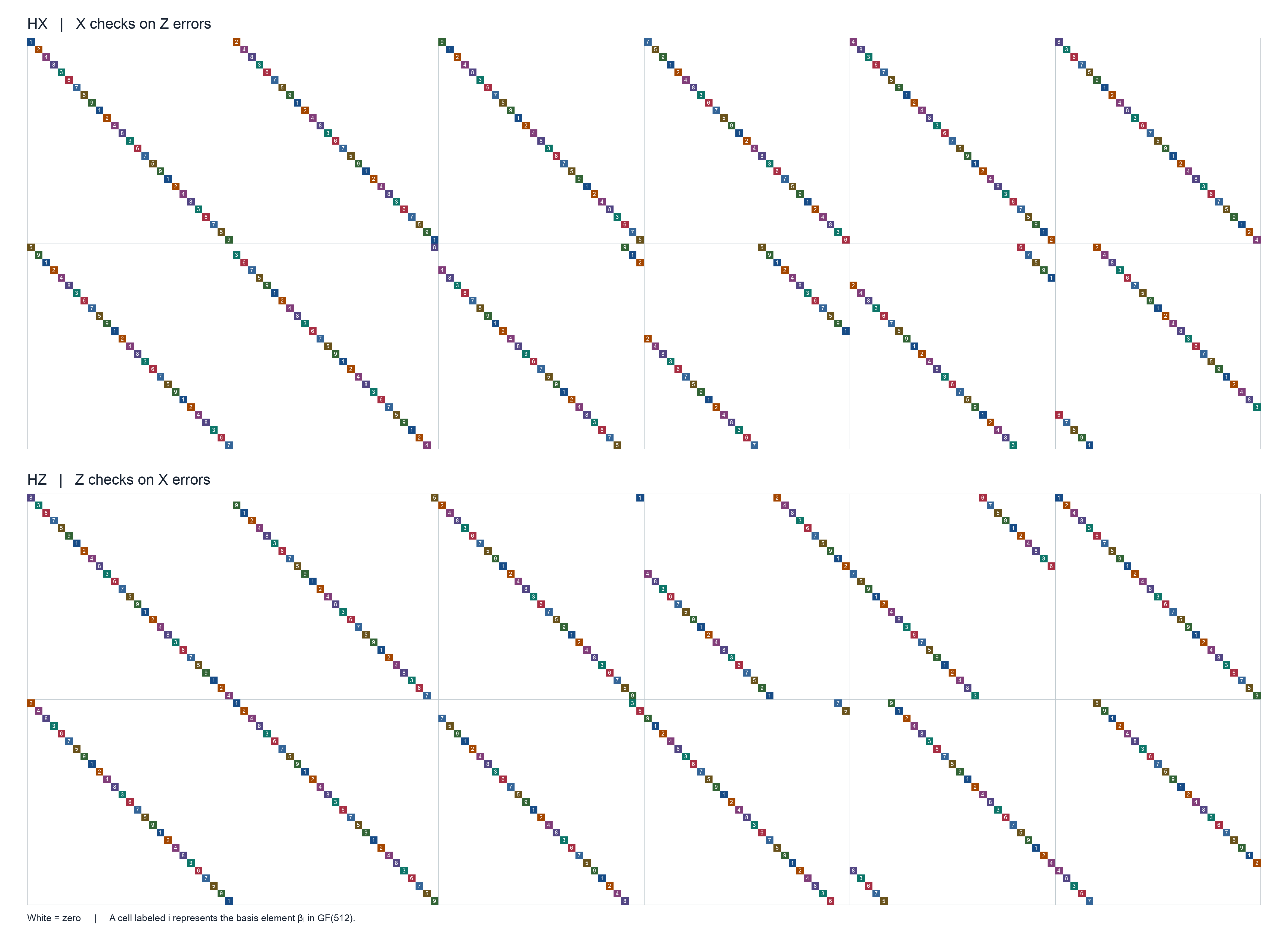}
\caption{Symbol checks for the $\CodeParams{1458}{486}{14}$ code. The upper matrix $\mathcal H_X$ checks $Z$ errors, and the lower matrix $\mathcal H_Z$ checks $X$ errors. Each has 54 rows and 162 columns. A colored cell labeled $i$ denotes $\beta_i$ and a white cell denotes zero. The grid divides each matrix into $27\times27$ blocks of the first lift. Each row meets six symbols and each column meets two checks of each type.}
\label{fig:symbol-checks}
\end{figure}

Figure~\ref{fig:symbol-checks} shows which terms enter each sum. Numbering rows and columns from one, the first $X$ check reads
\[
 \beta_1\zeta_{1}+\beta_2\zeta_{28}+\beta_9\zeta_{55}
 +\beta_7\zeta_{82}+\beta_4\zeta_{109}+\beta_8\zeta_{136}=\sigma^X_1.
\]
The coefficients of the two matrices obey a separate construction constraint, namely $\sum_v h^X_{cv}h^Z_{dv}=0$ for every $X$ row $c$ and $Z$ row $d$. On the positions they share, the pair-partition rule~\eqref{eq:coefficient-commutation} makes equal products cancel in characteristic two.

To recover the physical check matrices from Fig.~\ref{fig:symbol-checks}, replace each label $i$ by the block $B_i=M(\beta_i)$ in Table~\ref{tab:symbol-blocks} and each blank cell by the $9\times9$ zero matrix. For example, the first column of $B_1$ is $e_2$ because $\beta_1^2=\beta_2$. The $Z$ checks use $B_i^{\mathsf T}=B_i$, so the same table applies to both check types.

\FloatBarrier
\begin{table}[!htbp]
\centering
\caption{Binary matrices $B_i=M(\beta_i)$ for labels $i=1,\ldots,9$ in Fig.~\ref{fig:symbol-checks}. Black cells denote 1 and white cells denote 0. Column $j$ gives the coordinates of $\beta_i\beta_j$ in the ordered basis $(\beta_1,\ldots,\beta_9)$. Row $k$ gives the coefficient of $\beta_k$.}
\label{tab:symbol-blocks}
\includegraphics[width=.59\linewidth,height=.48\textheight,keepaspectratio]{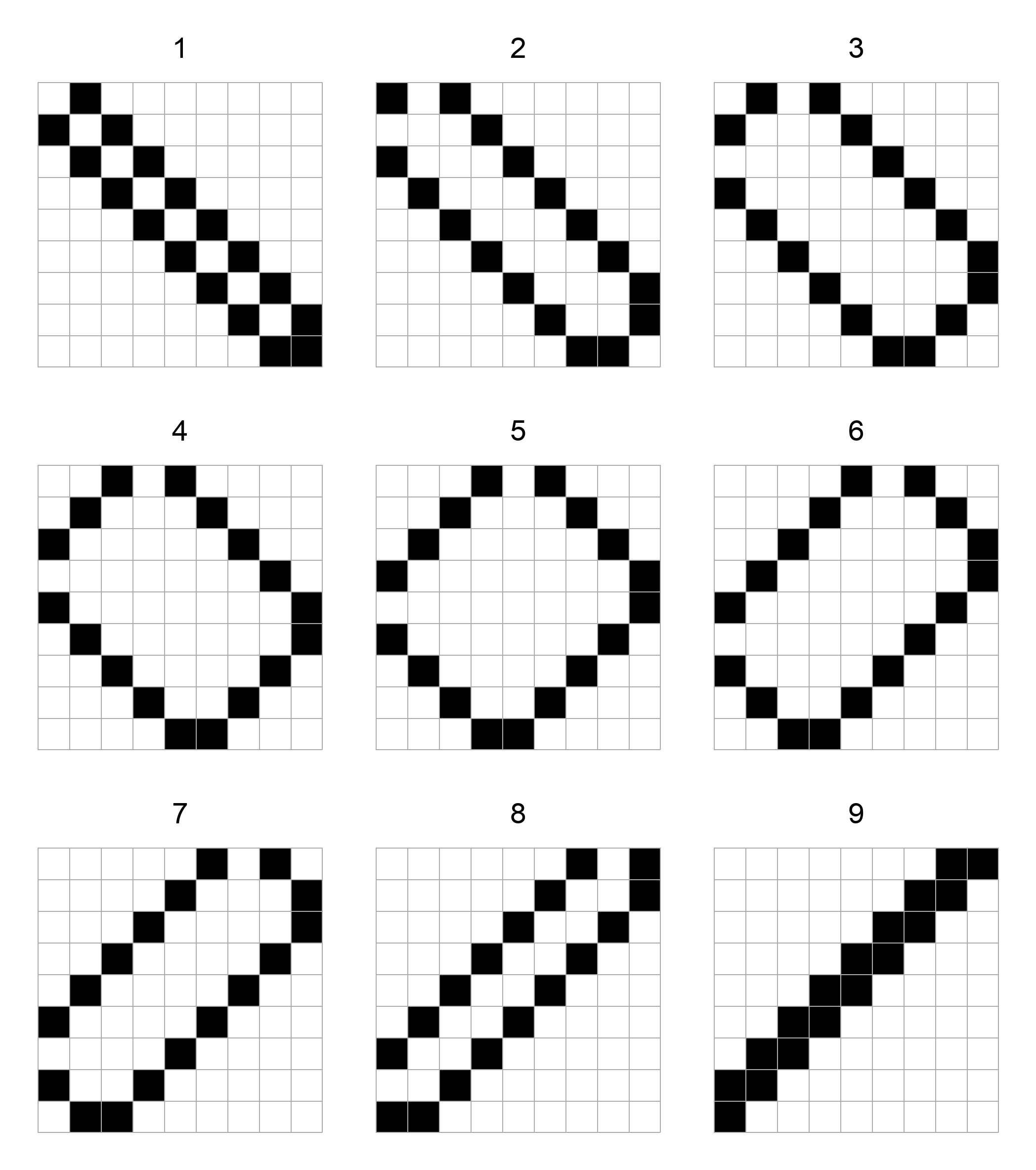}
\end{table}

On a graph with cycles, BP approximates the marginals, and the approximation depends on the factorization~\cite[Secs.~II and V]{factor-graphs}. Classical cluster-LDPC decoders exploit this dependence by using different nonbinary graphs for a fixed binary code~\cite{shams-cluster}. Here the second lift determines the grouping. A symbol-check message assigns a weight to each of $2^m$ patterns for one component. For example, the uniform distributions on $\{00,11\}$ and on $\{01,10\}$ have identical bit marginals but opposite parities. A message on the pair retains this distinction. We marginalize the resulting symbol belief to obtain the bit reliabilities used to select a binary correction.

\subsection{Selecting a correction using symbol reliabilities}\label{sec:primary-decoder}

Let $m$ be the extension degree of the second lift and set $q=2^m$. The proposed decoder represents the $X$ and $Z$ error components of each group of $m$ qubits by one element of $\F_q$ each. It uses the bit marginals from symbol BP as reliabilities for ordered-statistics decoding (OSD) of the binary syndrome equations. The implementation has three stages.

\begin{enumerate}
\item Run joint $X,Z$ BP on the $\F_q$ symbol graph. As in classical nonbinary BP, check updates permute messages by their edge coefficients and convolve them over the additive group~\cite{declercq-fossorier-nb}. The measured syndrome sets the required sum at each check, and the joint Pauli prior couples the two component estimates on each group of $m$ qubits~\cite[Methods, Eq.~(37)]{komoto-kasai}. Stop when the hard decision satisfies both syndromes or when BP reaches the iteration limit. Retain the syndrome test and the bit reliabilities.
\item Apply combination-sweep OSD to the binary syndrome equations using the BP reliabilities and channel priors~\cite[Sec.~3]{panteleev-kalachev}\cite[Sec.~V and App.~B]{roffe-osd}. Also generate candidates by fixing one estimated component and solving for the other. Select a syndrome-consistent correction of minimum Pauli weight among the candidates.
\item If the first-stage hard decision fails either measured syndrome, generate further candidates using qubit-level BP with several settings, normalized min-sum (NMS), conditional OSD, and local repair on cycles following the degeneracy-aware approach of~\cite[Sec.~VI-G, Alg.~5]{kasai-degeneracy}. Replace the second-stage correction only if a candidate satisfies both syndromes and has strictly smaller Pauli weight. Retain the second-stage correction on ties and whenever the first-stage hard decision satisfies both syndromes.
\end{enumerate}

The binary comparison decoder receives the same syndrome information and starts with qubit-level joint BP. Its second stage compares candidates from binary OSD and other updates. If the first-stage hard decision fails the syndrome test, its third stage searches additional candidates in the null spaces of the binary check matrices. Appendix~\ref{sec:decoder-methods} specifies both selection rules and their settings.

\section{Decoder performance on the same binary code}\label{sec:decoding}\label{sec:decoder-results}

We evaluate the $\CodeParams{1458}{486}{14}$ binary PP code on the depolarizing channel with perfect syndrome measurements. In this experiment the second lift has extension degree $m=9$, so $q=512$. The proposed decoder treats each error component on nine qubits as a symbol in $\F_{512}$. The binary decoder computes qubit-level reliabilities on the binary check graph. The two decoders also use different postprocessing rules (Appendix~\ref{sec:third-stage}). We compare the FER of their final corrections.

For a physical error $(x,z)$ and a correction $(\widehat x,\widehat z)$, decoding succeeds exactly when the residual satisfies
\[
 x+\widehat x\in\rowspan H_X,\qquad z+\widehat z\in\rowspan H_Z
\]
A frame error thus includes either a correction that fails a measured syndrome or a syndrome-consistent correction whose residual is a nontrivial logical operator.

\begin{figure}[H]
\centering
\includegraphics[width=.78\linewidth]{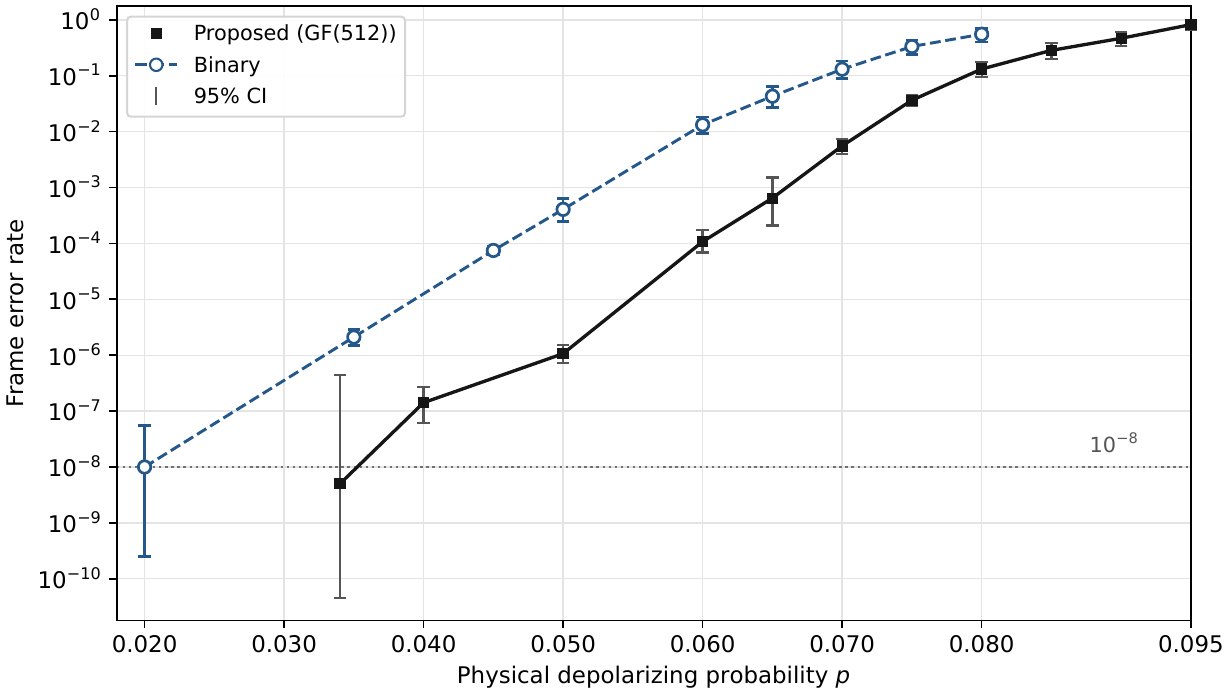}
\caption{Code-capacity FER for the $\CodeParams{1458}{486}{14}$ code. Both decoders use syndromes measured with the same binary check matrices, whose maximum check weights are 12 for both $X$ and $Z$. The horizontal coordinate $p$ is the depolarizing probability $\varepsilon$. The solid line connects the observed FERs of the proposed decoder using $\F_{512}$ reliabilities, and the dashed line connects those of the binary decoder. Error bars give 95\% confidence intervals based on the Clopper--Pearson method with the sampling plan for each point~\cite[Sec.~1]{clopper-pearson}. The dotted horizontal line marks $\mathrm{FER}=10^{-8}$.}
\label{fig:fer}
\end{figure}

Figure~\ref{fig:fer} compares the decoders on separate trial cohorts under the same code and channel conditions. The supplement~\cite{data} gives the trial counts, logical error counts, and interval procedure for each point.

Appendix~\ref{sec:stage-ablation} describes the paired-frame comparison used to assess the effect of additional candidates.

\section{Conclusion}

In all four codes, the sparse binary blocks of the second lift keep the weight of every physical $X$ and $Z$ check at most 12. The proposed decoder uses the finite-field representation of these same blocks to combine measured syndrome bits into symbol checks. On the $\CodeParams{1458}{486}{14}$ code, it achieved a lower observed frame error rate than the qubit-level binary decoder at every depolarizing probability tested with both decoders, using the same low-weight physical checks.

\appendix
\section{Finite-length decoding and evaluation}\label{sec:decoder-methods}

The decoder in Section~\ref{sec:primary-decoder} performs joint sum-product BP on the symbol representation and passes bit marginals to binary OSD. A first-stage hard decision that fails either measured syndrome triggers additional candidate generation from the same measured syndromes. We describe how candidates are generated and how the outputs are compared on the same frames.

\subsection{Joint BP over \texorpdfstring{$\F_{2^m}$}{GF(2^m)} and conditional binary OSD}
\label{sec:nb-decoder}

Let $m$ be the extension degree of the second lift and $q=2^m$ the field size. For each error component, the $m$ bits on a group of $m$ qubits form one symbol in $\F_q$. Each nonzero $m\times m$ binary block represents multiplication by its nonzero edge coefficient and thus permutes the $q$ symbol values. We use the transposed block in~\eqref{eq:binary-z} directly on the $Z$ side. Check updates permute messages by the edge coefficients and compute convolution by a Walsh--Hadamard transform on the additive group~\cite{kasai-sakaniwa-fft}. Let $A_v(x),B_v(z)$ be the respective products of incoming check messages for the $X,Z$ components of symbol $v$. With $p_\varepsilon$ the one-qubit error distribution, the joint symbol prior and approximate posterior are
\begin{equation}\label{eq:nb-prior}
 \Psi_\varepsilon(x,z)=\prod_{i=1}^m p_\varepsilon(x_i,z_i),\qquad
 \pi_v(x,z)\propto\Psi_\varepsilon(x,z)A_v(x)B_v(z)
\end{equation}
Here $(x,z)\in\F_q^2$, and $(x_i,z_i)$ are the binary coordinates on qubit $i$. Each variable update omits the destination check's message and sums over the opposite component, using the factorization of the prior into $m$ factors of size $2\times2$. At each parallel iteration, select the pair maximizing $\pi_v$ in~\eqref{eq:nb-prior} at each symbol. Stop if the hard decision satisfies both syndromes or after 100 iterations. We floor the check-message entries before normalization and use all symbol values without damping.

OSD generates candidates according to bit reliability~\cite[Sec.~II, p.~1381 and Sec.~IV-B, p.~1385]{fossorier-lin-osd}\cite[Sec.~3.1]{panteleev-kalachev}. First solve the two binary component equations using bit marginals from $\pi_v$. Generate a second candidate pair using the channel marginal $2\varepsilon/3$ for both components. Both decoders use the combination-sweep variant of OSD with search order 20 throughout. Given component probabilities $u_i$, form the hard decision $b_i=\mathbf{1}\{u_i>1/2\}$ and decode the residual $s+Hb^{\mathsf T}$ for check matrix $H$ and syndrome $s$. Clip the flip probabilities $\min(u_i,1-u_i)$ and run one parallel NMS iteration. The supplement gives the message floor, clipping bounds, and NMS coefficient~\cite{data} (decoder settings). Pass every nonzero residual to OSD and add the resulting correction to $b$. Include a syndrome-consistent BP hard decision among the candidates. Choose a pair $(x_0,z_0)$ minimizing the Pauli weight
\begin{equation}\label{eq:decoder-weight}
 w_{\mathrm P}(\widehat x,\widehat z)=|\supp(\widehat x)\cup\supp(\widehat z)|
\end{equation}
Then fix $x_0$ and solve for $Z$ by OSD, and fix $z_0$ and solve for $X$. For the random components $(X_i,Z_i)$ on qubit $i$, the conditional prior for $0<\varepsilon<3/4$ satisfies
\begin{equation}\label{eq:conditional-prior}
 \Pr(Z_i=1\mid X_i=0)=\frac{\varepsilon}{3-2\varepsilon},\qquad
 \Pr(Z_i=1\mid X_i=1)=\frac12
\end{equation}
Include these candidates and again minimize Pauli weight, breaking ties by lexicographic order of the binary arrays. For $\varepsilon<3/4$, this rule maximizes the probability of an individual Pauli error among the generated candidates. A logical class probability would require summing over the errors in the class.

\subsection{Generating additional candidates}
\label{sec:gate-candidate}

If the first-stage hard decision fails either syndrome, run qubit-level joint BP with four states per qubit for up to 100 iterations, stopping early if both syndromes match. If a mismatch persists, apply local repair on cycles and run NMS with different normalization factors for up to 100 iterations each~\cite[App.~C]{roffe-osd}. Previous work identified cycles involved in failed nonbinary decoding and used the cycle type to choose a correction~\cite{kasai-cycle}. Here the local solver takes candidate supports from short cycles and their unions in the graph whose edges are symbols and whose vertices are symbol checks. Fix the estimates outside the support and solve the residual syndrome equations on it. We retain a support only if the zero-extended kernel of the restricted matrix lies in the stabilizer space. When the estimate outside the support is correct, this is precisely the condition under which every local solution is logically equivalent to the true error~\cite[Sec.~VI-G, Prop.~1, Eq.~(42)]{kasai-degeneracy}. Enumerate all local solutions up to a prescribed kernel dimension. Above that limit, use kernel basis vectors to reduce weight until no further such update helps. For each component, retain the best distinct candidates ranked by Pauli weight with the opposite estimate fixed, and test combinations from the two lists.

When the initial qubit-level BP still leaves a mismatch, also vary the assumed error probability, iteration limit or NMS normalization. The decoder settings~\cite{data} give these values and the local search limits. Generate candidates by conditional OSD for each setting and minimize~\eqref{eq:decoder-weight} over them and the existing candidates. When using a modified prior $\varepsilon'$, use it in BP, in the OSD channel marginals and in~\eqref{eq:conditional-prior}. These extra settings do not repeat local repair. The same decoding rule applies at every measured point. The simulated physical error is used only to score the output.

\subsection{Candidate selection and evaluation on the original frames}\label{sec:third-stage}

Check the second-stage correction and the additional candidates against both measured syndromes. Adopt an additional candidate only if it satisfies both and strictly reduces the Pauli weight~\eqref{eq:decoder-weight}. Keep the second-stage output on ties and when the first-stage hard decision already satisfies both syndromes.

To evaluate the third stage, identify every trial whose first-stage hard decision failed a measured syndrome. Regenerate its physical error from the original seed and trial index and check its second-stage outcome against the original record. Where a different numerical environment failed to reproduce that outcome, repeat the computation on the original operating system. For frames passing the first-stage syndrome test, carry forward the second-stage outcome. Eligibility and selection use only the syndrome test and candidate weights. The physical error determines success after selection. Figure~\ref{fig:fer} divides the total final error count by the original number of trials.

The binary comparison decoder starts with up to 100 iterations of joint BP on the binary check graphs of $H_X,H_Z$, retaining the $X,Z$ correlation on each qubit. On every frame its second stage uses BP reliabilities and channel priors to generate conditional OSD candidates. It also retains the first-stage hard decision if both syndromes match. On a mismatch, it adds candidates from alternative BP and NMS settings and the local repair of Appendix~\ref{sec:gate-candidate}. The repair uses the PP wiring to select groups of qubits along cycles and solves binary equations on those supports. The BP messages of this decoder are computed on individual qubits. Among candidates satisfying both syndromes, select one of minimum Pauli weight, breaking ties lexicographically on the binary arrays.

The binary third stage runs if the first-stage hard decision fails a measured syndrome. For each component, choose up to eight nonpivot columns in increasing order of the absolute first-stage log-likelihood ratio. Add to the second-stage correction the sum of null-space vectors corresponding to at most two of these columns, and combine the $X$ and $Z$ candidates. Update only if a syndrome-consistent candidate has strictly smaller Pauli weight.

\subsection{Effect of the additional candidates}\label{sec:stage-ablation}

We compare the second-stage and final corrections on the same physical errors. The proposed-decoder results and binary-decoder results in the supplement~\cite{data} give the total trials, number eligible for additional candidates, and logical error counts for both outputs at each point.

\section{Optimal normal bases}
\label{sec:normal-basis-properties}

\begin{definition}[Normal and optimal normal bases]\label{def:optimal-normal-basis}
Let $m\ge1$. A basis of $\F_{2^m}$ over $\F_2$ is normal if it consists of the Frobenius conjugates of some $\theta\in\F_{2^m}$,
\begin{equation}\label{eq:normal-basis}
 \mathcal B=(\theta,\theta^2,\ldots,\theta^{2^{m-1}})
\end{equation}
In this basis the matrix $T=(t_{uv})_{0\le u,v<m}$ of multiplication by $\theta$ and the multiplication complexity $C(\mathcal B)$ are given by
\begin{equation}\label{eq:normal-basis-complexity}
 \theta\,\theta^{2^v}=\sum_{u=0}^{m-1}t_{uv}\theta^{2^u},\qquad
 t_{uv}\in\F_2,\qquad
 C(\mathcal B)=\#\{(u,v):t_{uv}\ne0\}
\end{equation}
A normal basis attaining the lower bound $C(\mathcal B)\ge2m-1$ is optimal~\cite{mullin}\cite[Eq.~(1) and the following discussion]{gao-lenstra}.
\end{definition}

\begin{definition}[Type-II optimal normal basis]\label{def:type-ii-basis}
An optimal normal basis of $\F_{2^m}$ over $\F_2$ is of type II if it consists of the Frobenius conjugates of $\theta=\zeta+\zeta^{-1}$, where $p=2m+1$ is prime and $\zeta$ is a primitive $p$th root of unity in characteristic two~\cite[Theorem, case (ii)]{gao-lenstra}.
\end{definition}

\begin{proposition}[Existence of a type-II optimal normal basis]\label{prop:type-ii-existence}
The field $\F_{2^m}$ admits the basis of Definition~\ref{def:type-ii-basis} if and only if $p=2m+1$ is prime and the class of 2 generates $(\mathbb Z/p\mathbb Z)^\times/\{\pm1\}$~\cite[Theorem, case (ii), and the subsequent irreducibility criterion]{gao-lenstra}. For prime $p$, the generator condition is equivalent to
\begin{equation}\label{eq:type-ii-existence}
 \operatorname{ord}_p(2)=2m
\quad\text{or}\quad
m\text{ is odd and }\operatorname{ord}_p(2)=m.
\end{equation}
Here $\operatorname{ord}_p(2)$ is the least positive $s$ such that $2^s\equiv1\pmod p$. Under these conditions, for a primitive $p$th root $\zeta\in\F_{2^{2m}}$, the element $\theta=\zeta+\zeta^{-1}$ has degree $m$ over $\F_2$, and its conjugates form a normal basis of complexity $2m-1$.
\end{proposition}

For any admissible $m\ge1$, fix a primitive $p$th root $\zeta\in\F_{2^{2m}}$ and put $\beta_i=\zeta^i+\zeta^{-i}$. Indices are taken modulo $p$, with $\beta_{-i}=\beta_i$ and $\beta_0=0$. By Proposition~\ref{prop:type-ii-existence}, doubling cycles through the nonzero residues up to sign. Thus $(\beta_i)_{i=1}^m$ reorders the type-II basis in~\eqref{eq:normal-basis}. We use this order throughout.

\begin{definition}[Multiplication matrix]\label{def:multiplication-matrix}
Write $[x]$ for the coordinate column of $x\in\F_{2^m}$ in $(\beta_1,\ldots,\beta_m)$. For $a\in\F_{2^m}$, its binary $m\times m$ multiplication matrix $M(a)$ satisfies $[ax]=M(a)[x]$. Column $j$ is the coordinate column of $a\beta_j$.
\end{definition}

\begin{proposition}[Sparse multiplication and the Frobenius map]\label{prop:multiplication-properties}
With the basis of Proposition~\ref{prop:type-ii-existence} and the matrices of Definition~\ref{def:multiplication-matrix}, the basis elements satisfy
\begin{equation}\label{eq:product}
 \beta_i\beta_j=\beta_{i+j}+\beta_{i-j}
\end{equation}
Each $M(\beta_i)$, $1\le i\le m$, has one row and one column of weight one. All other rows and columns have weight two. Moreover, $M(\beta_i)^{\mathsf T}=M(\beta_i)$.

Let $Q$ be the permutation matrix for $\ell\mapsto[2\ell]$, where $[2\ell]$ represents $2\ell$ modulo $p$ up to sign in $\{1,\ldots,m\}$. This permutation is a single $m$-cycle, and for any $a,b\in\F_{2^m}$,
\begin{equation}\label{eq:multiplication-identities}
 M(a)M(b)=M(ab),\qquad QM(a)Q^{\mathsf T}=M(a^2)
\end{equation}
\end{proposition}
\begin{proof}
Expanding the product of two elements $\beta_i=\zeta^i+\zeta^{-i}$ gives~\eqref{eq:product}~\cite[Proof of the ``if'' part, case (ii)]{gao-lenstra}. In column $j$, one term vanishes exactly when $j=i$. All other columns contain two distinct terms. For output index $k$, the contributing input indices are $k-i$ and $k+i$ up to sign. Omitting the zero index leaves one term at $k=i$ and two distinct terms in every other row. Entry $(k,j)$ equals one precisely when $k\equiv\pm i\pm j\pmod p$ for some choice of signs. Interchanging $k$ and $j$ preserves the condition, proving symmetry.

Proposition~\ref{prop:type-ii-existence} gives the single cycle, and $\beta_\ell^2=\beta_{[2\ell]}$ implies $[x^2]=Q[x]$. Composing multiplication maps and applying $(ax)^2=a^2x^2$ gives~\eqref{eq:multiplication-identities}.
\end{proof}

\section{Field representation of the block placement and choice of extension degree}\label{sec:construction}

Let $J$ be positive and $L\ge2$ even. Both check types have $J$ block rows and $L$ block columns. Exponent arrays $E,D$ specify the first lift. In field coordinates, arrays $A,B$ specify the initial block labels of the second lift. We use these arrays to verify equality of the paired block products and derive the binary check weights. We then explain the choice $m=9$ for the two shorter codes.

\subsection{Pair-partition wiring from exponent arrays}
\label{sec:construction-wiring}

For circulant size $P\ge1$, let the $X$ and $Z$ exponent arrays be
\begin{equation}\label{eq:exponent-arrays}
 E=(e_{ij}),\qquad D=(d_{ij}),\qquad E,D\in(\mathbb Z/P\mathbb Z)^{J\times L}
\end{equation}
Index block rows by $i=0,\ldots,J-1$ and block columns by $j=0,\ldots,L-1$. Write $(j,t)$ for a symbol coordinate, with $t\in\mathbb Z/P\mathbb Z$, and $X_i,Z_i$ for the respective block rows. In column $j$, check $r$ of $X_i$ meets symbol $t=r-e_{ij}$, while check $r$ of $Z_i$ meets symbol $t=r-d_{ij}$. For each type, the symbol row and column weights are $L$ and $J$.

For each pair $(i,k)$ of $X$ and $Z$ block rows, choose a partition $\mathcal P_{ik}$ of $\{0,\ldots,L-1\}$ into pairs. Each pair $\{j,j'\}\in\mathcal P_{ik}$ satisfies
\begin{equation}\label{eq:paired-differences}
 e_{ij}-d_{kj}=e_{ij'}-d_{kj'}\pmod P
\end{equation}
as in~\cite[Secs.~II-B--II-C]{okada-kasai}. Checks $r$ of $X_i$ and $s$ of $Z_k$ meet in column $j$ precisely when $r-s=e_{ij}-d_{kj}$. Their common positions are therefore a union of pairs. If several pairs give the same difference, the checks can overlap in four or more positions. The partitions impose wiring and coefficient constraints. Once $E,D,A,B$ are fixed, these arrays alone determine the binary matrices.

\subsection{Binary block labels as field coefficients}
\label{sec:construction-coefficients}
\label{sec:normal-basis-application}

Use the type-II optimal normal basis of Definition~\ref{def:type-ii-basis} in Appendix~\ref{sec:normal-basis-properties}. Take $m$ satisfying Proposition~\ref{prop:type-ii-existence} and put $p=2m+1$. We also require $m\mid P$ so that coefficient placement is periodic on the circulant.

Identifying the initial label $u$ of Section~\ref{sec:binary-lift} with the basis element $\beta_u$ gives the coefficient arrays
\begin{equation}\label{eq:initial-coefficients}
 A=(a_{ij}),\qquad B=(b_{ij}),\qquad
 a_{ij},b_{ij}\in\{\beta_1,\ldots,\beta_m\}
\end{equation}
for the $X$ and $Z$ sides, respectively. Both have size $J\times L$. Restricting coefficients to these $m$ basis elements gives the weight bound in Proposition~\ref{prop:multiplication-properties}.

The coefficients at cyclic position $r$ are
\begin{equation}\label{eq:coefficient-placement}
 a_{ij}(r)=a_{ij}^{\,2^r},\qquad
 b_{ij}(r)=b_{ij}^{\,2^r}
\end{equation}
Here $r$ is a nonnegative representative of the cyclic position. Since $\beta_u^{2^r}=\beta_{[2^ru]}$, this formula gives the prescribed binary labels. Squaring permutes the basis elements, so every coefficient matrix still has row and column weights at most two (Proposition~\ref{prop:multiplication-properties}). Since $m\mid P$, both $a_{ij}(r+P)=a_{ij}(r)$ and $b_{ij}(r+P)=b_{ij}(r)$ hold. The choice of representative is immaterial. Choose $A,B$ to satisfy~\eqref{eq:coefficient-commutation}.

In binary coordinates, squaring a coefficient corresponds to a permutation of basis indices. Combining that permutation with a shift in symbol position allows the distance search to use one root per coordinate orbit (Appendix~\ref{sec:construction-symmetry}).

\subsection{Commutation and physical check weight}
\label{sec:construction-binary}

With the multiplication matrices of Definition~\ref{def:multiplication-matrix}, the $m\times m$ blocks of the binary checks from Section~\ref{sec:binary-lift} are
\begin{align}
 [H_X]_{(i,r),(j,t)}
 &=\begin{cases}
 M\bigl(a_{ij}(r)\bigr),&t=r-e_{ij},\\
 0,&\text{otherwise},
 \end{cases}\label{eq:binary-x}\\
 [H_Z]_{(i,r),(j,t)}
 &=\begin{cases}
 M\bigl(b_{ij}(r)\bigr)^{\mathsf T},&t=r-d_{ij},\\
 0,&\text{otherwise}.
 \end{cases}\label{eq:binary-z}
\end{align}
Position indices are taken modulo $P$. Both matrices have dimensions $JPm\times LPm$, giving $n=LPm$ physical qubits. For fixed $J,L,P,m$ and basis, $(E,D,A,B)$ specifies the construction.

For each $i,k$, each $\{j,j'\}\in\mathcal P_{ik}$, and each $r,s$ with $r-s=e_{ij}-d_{kj}$, impose
\begin{equation}\label{eq:coefficient-commutation}
 a_{ij}(r)b_{kj}(s)=a_{ij'}(r)b_{kj'}(s)
\end{equation}
on the initial coefficients. Taking $0\le\delta<P$ to represent the common exponent difference of the pair, it suffices to check once that
\[
 a_{ij}^{\,2^\delta} b_{kj}=a_{ij'}^{\,2^\delta} b_{kj'}
\]
This is~\eqref{eq:coefficient-commutation} at $(r,s)=(\delta,0)$. Raising it to the power $2^s$ gives~\eqref{eq:coefficient-commutation} at every corresponding position because $r\equiv\delta+s\pmod P$ and $m\mid P$.

By Proposition~\ref{prop:multiplication-properties}, $M(u)M(v)=M(uv)$. Thus each pair contributes two identical matrices to $H_XH_Z^{\mathsf T}$. They cancel in characteristic two, giving $H_XH_Z^{\mathsf T}=0$.

Each multiplication block and its transpose have row and column weights at most two (Proposition~\ref{prop:multiplication-properties}). With $L$ nonzero blocks per symbol check and $J$ per symbol column, the binary row and column weights are at most $2L$ and $2J$, respectively. Each nonzero block has just one row of weight one. Thus, if $m>L$, at least $m-L$ binary rows of each symbol check attain weight $2L$. Likewise, if $m>J$, each symbol column contains a binary column of weight $2J$. These weights refer to the matrices in~\eqref{eq:binary-x} and~\eqref{eq:binary-z}.

The number of logical qubits is $k=LPm-\rank H_X-\rank H_Z\ge(L-2J)Pm$. When both matrices have full row rank, the rate is $k/n=1-2J/L$.

\subsection{Choice of extension degree}\label{sec:de-design}

The two shorter codes have $P=27,54$. To use a common degree satisfying the periodicity condition in~\eqref{eq:coefficient-placement}, we need $m\mid\gcd(27,54)=27$. Degree 27 is inadmissible because $2m+1=55$ is composite (Proposition~\ref{prop:type-ii-existence}). Degree nine admits type-II basis elements and keeps the maximum binary row weight at 12. A separate density-evolution benchmark of nonbinary joint BP on independent $(2,6)$ graphs~\cite{de-evidence} found a transition interval of $9.325$--$9.350\%$ with these degree-nine coefficients. This informed the degree choice. In the fixed PP graph, checks of opposite types share symbols in pairs and their coefficients obey~\eqref{eq:coefficient-commutation}. Section~\ref{sec:decoding} evaluates its finite-length performance.

\section{Distance verification for the four codes}\label{sec:results}

For each code in Table~\ref{tab:main-results}, we obtain a lower bound by excluding nontrivial logical operators of both types through an instance-specific weight $W$. Explicit logical operators give upper bounds. The search matrices agree with those reconstructed from the exponent arrays and initial labels in the supplement~\cite{data}. All four codes have $(J,L)=(2,6)$. Binary Gaussian elimination gives $\rank H_X=\rank H_Z=2Pm$, hence $n=6Pm$ and $k=2Pm$. Since $m>L>J$, Appendix~\ref{sec:construction-binary} gives maximum row weight 12 and maximum column weight four for both types.

\subsection{Reducing the search by coordinate symmetry}\label{sec:construction-symmetry}

Write physical coordinates as $(j,t,\ell)$, $1\le\ell\le m$. We adapt the cyclic symmetry reduction for PP codes~\cite[Prop.~4]{okada-kasai} to coefficients that square with each shift. Define
\begin{equation}\label{eq:symmetry}
 \sigma(j,t,\ell)=(j,t+1,[2\ell])
\end{equation}
where brackets select the representative from $1$ to $m$ modulo $p=2m+1$ up to sign. The squaring permutation $Q$ of Proposition~\ref{prop:multiplication-properties} satisfies $QM(a)Q^{\mathsf T}=M(a^2)$, and transposing gives the corresponding relation for transposed blocks. Under~\eqref{eq:coefficient-placement}, $\sigma$ therefore preserves the row sets of $H_X$ and $H_Z$ separately. It preserves the type, weight and nontriviality of a logical operator. Since $t$ has period $P$ and $m\mid P$, each orbit has length $P$ and there are $Lm$ orbits.

Fix a total order on the coordinates and choose the smallest coordinate of each orbit as a root. Given a nonempty support, let $v$ be the smallest coordinate in the union of all orbits that meet it. A power of $\sigma$ moves a support point in the orbit of $v$ to $v$. The translated support contains $v$ and no smaller coordinate. Thus a search rooted at $v$ may exclude all earlier coordinates. For $P=27,m=9$, only 54 of the 1458 coordinates are needed as roots for each type.

\subsection{A search preserving minimum-weight logical operators}\label{sec:search}

Set $(H,G)=(H_Z,H_X)$ for $X$ and $(H,G)=(H_X,H_Z)$ for $Z$. For binary row vectors, write $\ker H=\{u:Hu^{\mathsf T}=0\}$. The distance of each type is the minimum Hamming weight in $\ker H\setminus\rowspan G$. A nontrivial mixed Pauli logical has at least one nontrivial component of weight at most its total weight, so $d=\min(d_X,d_Z)$~\cite[Sec.~2.1]{qedist}. We enumerate irreducible supports by branch and bound~\cite[Sec.~V]{dumer}\cite[Sec.~V-A, Alg.~2 and Prop.~5]{okada-kasai}\cite[App.~B.1]{design-principles}\cite[Secs.~3.1--3.4]{qedist} using the following property.

\begin{lemma}\label{lem:partial}
Let $u$ have minimum weight in $\ker H\setminus\rowspan G$. Every nonempty proper subset of its support has nonzero syndrome. Moreover, for every $g\in\rowspan G$, $|\supp(u)\cap\supp(g)|\le\wt(g)/2$.
\end{lemma}
\begin{proof}
Suppose the indicator $v$ of a nonempty proper subset has zero syndrome. If $v\notin\rowspan G$, then $v$ is a lighter nontrivial logical. If $v\in\rowspan G$, then $u+v$ is one. Both contradict minimality. For the overlap bound, $u+g$ represents the same logical class and $\wt(u+g)=\wt(u)+\wt(g)-2|\supp(u)\cap\supp(g)|$.
\end{proof}

Extend a support $S$ from a root. At nonzero syndrome, choose a check of odd parity. Any completion uses at least one available coordinate of that check. Order those coordinates and branch on the earliest one used, excluding earlier choices in that branch. Upon reaching zero syndrome, test membership in $\rowspan G$. By Lemma~\ref{lem:partial}, no further extension is necessary. The lemma also closes a branch if its overlap with a known stabilizer exceeds half the stabilizer weight. Parity constraints give lower bounds on the additional weight. Remove branches that cannot be completed within the remaining budget $W-|S|$ (Appendix~\ref{sec:search-details}).

For parallel execution, the searches for a given root share an initial traversal. At a prescribed support size, the remaining subtrees are assigned to partitions. Appendix~\ref{sec:search-details} explains how the completed partitions cover all subtrees. If neither type yields a logical operator through weight $W$, preservation of minimum-weight supports implies $d\ge W+1$.

\subsection{Distance bounds and witnesses}

For $P=27$ and $54$, we excluded nontrivial logical operators of both types through weights 13 and 15, respectively. An $X$ logical of weight 14 for $P=27$ and a $Z$ logical of weight 16 for $P=54$ attain the corresponding lower bounds. The support lists~\cite{data} allow checks of zero syndrome and nonmembership in the stabilizer row space. The resulting parameters are $\CodeParams{1458}{486}{14}$ and $\CodeParams{2916}{972}{16}$.

For $P=26$, neither type has a nontrivial logical of weight at most 31. A weight-34 $X$ vector $u$ satisfies $H_Zu^{\mathsf T}=0$, and appending $u$ to $H_X$ raises its rank from 1352 to 1353. This gives $\CodeParams{4056}{1352}{32\le d\le34}$. For $P=69$, both searches excluded weights through 29. A weight-46 $Z$ vector has zero syndrome and inner product one with a zero-syndrome vector of the opposite type. Hence the parameters are $\CodeParams{9522}{3174}{30\le d\le46}$. The search summary~\cite{data} records the search settings and completed partition counts.

\section{Construction data and distance-search records}\label{sec:distance-data}

The supplement~\cite{data} contains the matrices, logical witnesses and computational records for all four codes. We describe how to reconstruct the matrices and check search coverage.

\subsection{Checking the block placement and logical witnesses}

For each block row and type, the construction arrays~\cite{data} list the shifts and initial labels in column order. Initial label $u$ specifies $B_u$ and gives label $[2^ru]$ at position $r$. Its field coefficient is initially $\beta_u$, as in~\eqref{eq:coefficient-placement}.

For every $X,Z$ block-row pair in all four codes, the three column pairs in~\eqref{eq:paired-differences} give distinct exponent differences. Thus two checks sharing a symbol overlap at exactly two positions. We verified that when the $X$ coefficients there are $a,b$, the corresponding $Z$ coefficients are $b,a$. The contribution to $H_XH_Z^{\mathsf T}$ is $M(a)M(b)+M(b)M(a)=0$.

For every code we reconstructed both binary matrices from the arrays and compared them with the search matrices after aligning coordinates. For $P=26$ the search orders coordinates by orbit, so~\eqref{eq:symmetry} advances one position within each orbit. The other three searches use symbol order and apply~\eqref{eq:symmetry} directly.

The witness supports~\cite{data} for the two shorter codes number $(j,t,\ell)$ by $(jP+t)m+\ell-1$. The $X$ operator for $P=27$ and the $Z$ operator for $P=54$ have zero syndrome against the opposite checks. Appending either operator to the same-type check matrix increases its rank by one. Both are therefore nontrivial and their weights bound the distances from above.

\subsection{Pruning and coverage of the search partitions}\label{sec:search-details}

Given a partial support $S$ and weight limit $W$, the budget for new coordinates is $b=W-|S|$. For each available coordinate $v$, let $x_v$ indicate whether the completion uses it. If a check meets $S$ in odd parity, its available set $R_{\mathrm{o}}$ must satisfy $\sum_{v\in R_{\mathrm{o}}}x_v\ge1$. For an even check with available set $R_{\mathrm{e}}$, we need $\sum_{u\in R_{\mathrm{e}}\setminus\{v\}}x_u-x_v\ge0$ for every $v\in R_{\mathrm{e}}$. Form a nonnegative integer combination of these inequalities, written $\sum_v c_v x_v\ge\Lambda$. Choose the multipliers so that every $c_v\le\Delta=2$. Then
\begin{equation}\label{eq:budget}
 \Lambda\le\sum_v c_v x_v\le\Delta\sum_v x_v\le\Delta b
\end{equation}
This is the weighted-check lower bound on the additional weight~\cite[Secs.~3.2--3.3 and App.~A.2]{qedist}. If $\Lambda>\Delta b$, no completion exists. If $\Lambda-c_v>\Delta(b-1)$, exclude a branch adding $v$. Adding $v\in R_{\mathrm{e}}$ requires another coordinate $u$ in the same check. Thus also exclude this branch if $b<2$, or if every $u\in R_{\mathrm{e}}\setminus\{v\}$ gives $\Lambda-c_v-c_u>\Delta(b-2)$. If the number of odd checks exceeds $b$ times the maximum search-matrix column weight, $b$ coordinates cannot restore even parity. Likewise, $b+1$ odd checks with pairwise disjoint available sets require more than $b$ distinct additions.

The search matrix may include a redundant check obtained by summing the $m$ binary rows of one symbol check. Each multiplication block has exactly one column of odd weight (Proposition~\ref{prop:multiplication-properties}), so this sum has weight $L$, equal to six in all four examples, for both types. Retaining the original rows preserves the row space. This corresponds to using the two binary components and their sum over $\F_4$~\cite[App.~A.1]{group-valued}.

Starting from each root with the same branching rule, assign an integer $h$ determined by the path to each node at support size $s$~\cite[App.~A.3]{qedist}. Search its subtree in partition $h\bmod M$. Subtrees with the same residue are each explored. Refining partition $i$ modulo $M$ to modulus $qM$ gives the disjoint child classes $i+jM\pmod{qM}$, $0\le j<q$, whose union is the parent. The traversal common to all partitions handles branches terminating before size $s$. If completed partitions cover every original residue and the common traversal and assigned subtrees yield no logical operator through weight $W$, the distance of that type is at least $W+1$.

The search summary~\cite{data} gives $W$, root counts, split sizes, moduli, and completed partitions of both types. For $P=26$ the search added redundant checks after the common traversal. For $P=69$ it used them from the root. For both codes we checked the recorded residue coverage and total assigned subtrees. For $P=27,54$ we reran every partition on the original matrices and matched completion and search counts to the records.

\par\medskip
\begingroup
\small
\setlength{\baselineskip}{0.91\baselineskip}

\endgroup

\end{document}